\documentclass[11pt,reqno]{amsart}

\usepackage[a4paper,margin=2.4cm]{geometry}
\usepackage{microtype}
\usepackage{mathtools,amssymb,amsthm,bm}
\usepackage{amsaddr}
\usepackage{aliascnt}
\usepackage{tikz}
\usepackage{tikz-cd}
\usetikzlibrary{arrows.meta, positioning, calc, decorations.pathmorphing}
\tikzcdset{arrow style=tikz, diagrams={>={Stealth[length=2.2mm]}}}
\usepackage[hidelinks]{hyperref}
\usepackage[nameinlink,noabbrev]{cleveref}

\theoremstyle{plain}
\newtheorem{theorem}{Theorem}[section]
\newaliascnt{proposition}{theorem}
\newtheorem{proposition}[proposition]{Proposition}
\aliascntresetthe{proposition}
\newaliascnt{lemma}{theorem}
\newtheorem{lemma}[lemma]{Lemma}
\aliascntresetthe{lemma}
\newaliascnt{corollary}{theorem}
\newtheorem{corollary}[corollary]{Corollary}
\aliascntresetthe{corollary}
\newaliascnt{conjecture}{theorem}

\aliascntresetthe{conjecture}

\crefname{conjecture}{conjecture}{conjectures}
\Crefname{conjecture}{Conjecture}{Conjectures}
\crefname{assumption}{assumption}{assumptions}
\Crefname{assumption}{Assumption}{Assumptions}
\crefname{definition}{definition}{definitions}
\Crefname{definition}{Definition}{Definitions}
\crefname{proposition}{proposition}{propositions}
\Crefname{proposition}{Proposition}{Propositions}
\crefname{lemma}{lemma}{lemmas}
\Crefname{lemma}{Lemma}{Lemmas}
\crefname{corollary}{corollary}{corollaries}
\Crefname{corollary}{Corollary}{Corollaries}
\crefname{remark}{remark}{remarks}
\Crefname{remark}{Remark}{Remarks}
\crefname{example}{example}{examples}
\Crefname{example}{Example}{Examples}
\crefname{theorem}{theorem}{theorems}
\Crefname{theorem}{Theorem}{Theorems}

\theoremstyle{definition}
\newaliascnt{definition}{theorem}
\newtheorem{definition}[definition]{Definition}
\aliascntresetthe{definition}
\newaliascnt{assumption}{theorem}

\aliascntresetthe{assumption}
\newaliascnt{example}{theorem}

\aliascntresetthe{example}

\theoremstyle{remark}
\newaliascnt{remark}{theorem}
\newtheorem{remark}[remark]{Remark}
\aliascntresetthe{remark}

\newcommand{\cH}{\mathcal H}
\newcommand{\cD}{\mathcal D}

\newcommand{\ii}{\mathrm{i}}
\newcommand{\dd}{\,\mathrm d}
\newcommand{\Dom}{\operatorname{Dom}}

\newcommand{\Ran}{\operatorname{Ran}}
\newcommand{\Ker}{\operatorname{Ker}}
\newcommand{\supp}{\operatorname{supp}}

\newcommand{\alp}[1]{\alpha^{1}_{(#1)}}
\newcommand{\bet}[1]{\alpha^{0}_{(#1)}}

\newcommand{\SAtoB}{S_{A\to B}}

\newcommand{\LorB}{\mathcal L_{B\triangleright S}}

\title[Dirac generators and quantum reference frames]
{Dirac generators and quantum reference frames in \(1+1\) dimensions}

\author[Karim El Houdaigui]{Karim El Houdaigui\textsuperscript{}}

\address{\scriptsize\textsuperscript{}\textit{LaBRI, Université de Bordeaux, CNRS, Bordeaux INP, UMR-5800, France}}
\email{karim.el-houdaigui@labri.fr}
\date{7 July 2026.}


\usepackage{needspace}
\AddToHook{env/theorem/before}{\Needspace{3\baselineskip}}
\AddToHook{env/corollary/before}{\Needspace{3\baselineskip}}
\AddToHook{env/proposition/before}{\Needspace{3\baselineskip}}
\AddToHook{env/lemma/before}{\Needspace{3\baselineskip}}
\AddToHook{env/definition/before}{\Needspace{3\baselineskip}}
\AddToHook{env/remark/before}{\Needspace{3\baselineskip}}
\begin{document}

\begin{abstract}
In a sum of single-particle Dirac generators, each momentum multiplies a matrix on its own particle's spinor space. We determine how a change of spatial quantum reference frame in one dimension acts on the larger class of constant-coefficient first-order generators and on the domains of their closures. A separated Dirac generator remains separated precisely when the kinetic coefficient of the exchanged frame particle vanishes. Conversely, prescribing a separated target fixes the mixed kinetic term in its preimage. For two ideal rapidity frames, group averaging yields a common physical Hilbert space. Its two unitary reductions determine how the change of frame acts on energy and momentum, including their maximal spectral domains. For a free massive Dirac probe, restriction to the positive mass shell followed by reconstruction intertwines the action on spacetime test spinors with the unitary change of frame on the solution space.
\end{abstract}

\maketitle

\section{Introduction}\label{sec:introduction}\label{app:bibliographic-orientation}

Suppose that an observer uses a particle \(B\) as the spatial origin for a probe \(S\). In passing from the coordinates of a frame \(A\) to those of \(B\), the probe acquires the relative position \(x_S-x_B\). Which momentum is conjugate to this coordinate, and which spinor matrix multiplies it in a Dirac generator? For the position transformation of Giacomini, Castro-Ruiz and Brukner~\cite[Eqs.~(1a)--(2)]{GCB2019}, the conjugate momentum pulls back to \(p_S\), while the momentum \(p_B\) of the incoming frame becomes the negative sum of the two new momenta. Consequently a matrix multiplying \(p_B\) in the original generator also multiplies the probe momentum in the new frame.

We first ask when a change of frame can preserve a sum of separated Dirac kinetic terms, each with a matrix acting on the spinor of the same particle. The larger class of first-order generators with constant matrix coefficients is closed under the transformation. Its coefficient map is invertible, so one can prescribe a target generator and determine its source. For a separated target with unit frame kinetic coefficient, the source contains \(-\alpha^1_{(B)}\hat p_S\). Its sign and coefficient are fixed by the coordinate transformation. No choice of masses can restore separation for a separated source with a nonzero frame kinetic term. The calculation in \cref{sec:normal-form} also identifies the domains of the closed operators, including cases in which cancellations enlarge the domain beyond the intersection of the individual derivative domains.

A relativistic change of frame poses a different question. A Dirac Hamiltonian singles out a time direction. A change of inertial frame acts on spacetime arguments and spinor components, whereas probabilities belong to a unitary one-particle representation. To compare the two descriptions, one needs both a rule for changing the quantum frame and a map from test spinors to physical states. We take the orientations of two ideal frames to be their rapidities. A common shift of the two rapidities leaves their difference unchanged. Averaging over that shift gives the physical inner product. Reduction relative to either frame then gives a wave function of the relative rapidity with values in the probe Hilbert space.

De la Hamette and Galley~\cite{HametteGalley2020} give reversible changes of frame for regular group actions. In the perspective-neutral formulation, de la Hamette et al.~\cite[Cor.~2, Eq.~(112) and Thm.~4]{Hamette2021} identify the physical inner product with the reduced one for unimodular groups and express a change of perspective as the composition of two reductions. Apadula, Castro-Ruiz and Brukner~\cite[Eqs.~(29)--(36)]{Apadula2024} give the corresponding collinear Lorentz transformation, including the controlled boost and frame exchange. We specialize these constructions to two regular rapidity frames, determine the maximal domains of the transformed momentum operators, and carry the reduction through for a free massive Dirac probe. The physical inner product is calculated on an explicit test space, as required for averaging over a noncompact group~\cite{Marolf1995,GiuliniMarolf1999,Louko2005}. Lake and Miller~\cite{LakeMiller2023} give an alternative operational definition under which changes of frame need not be unitary.

The link between the two relativistic actions is restriction to the positive mass shell. Boosting a spacetime test spinor and then reconstructing its positive-energy solution gives the same state as reconstructing first and changing frame in the one-particle Hilbert space. This identity is the content of \cref{cor:dirac-shell-compatibility}. It compares two actions within the Lorentz construction. Relating either of them to the fixed-time canonical transformation would require an additional identification of representations.

\section{The fixed-time canonical transformation}\label{sec:kinematics}

\subsection{Hilbert spaces and common domain}\label{ass:core-nr}

We work in units \(\hbar=c=1\) and take \(m_A,m_B,m_S>0\). Each system
\(X\in\{A,B,S\}\) has Hilbert space \(\cH_X=L^2(\mathbb R,\dd x)\otimes\mathbb C_X^2\).
The external systems in perspective \(A\) are \(B,S\), and those in
perspective \(B\) are \(A,S\). After grouping the spatial and spinor factors,
the two spaces are
\[
 \begin{aligned}
 \cH^{(A)}_{BS}&=\cH_B\otimes\cH_S
      \simeq L^2(\mathbb R^2;\mathfrak S^{(A)}_{BS}),
 &\mathfrak S^{(A)}_{BS}&=\mathbb C_B^2\otimes\mathbb C_S^2,\\
 \cH^{(B)}_{AS}&=\cH_A\otimes\cH_S
      \simeq L^2(\mathbb R^2;\mathfrak S^{(B)}_{AS}),
 &\mathfrak S^{(B)}_{AS}&=\mathbb C_A^2\otimes\mathbb C_S^2 .
 \end{aligned}
\]
In the source we write \((\hat x_Y,\hat p_Y)\), \(Y=B,S\), and in the target
\((\hat q_Y,\hat\pi_Y)\), \(Y=A,S\). Positions act by multiplication and
momenta by \(-\ii\) times the corresponding partial derivative. In each
perspective \(\cD_{\rm nr}\) denotes the Schwartz space on \(\mathbb R^2\)
tensored with its spinor space. On this common invariant test domain the
canonical commutators are \([\hat x_Y,\hat p_Z]=\ii\delta_{YZ}I\) and
\([\hat q_Y,\hat\pi_Z]=\ii\delta_{YZ}I\). We first compare differential
expressions there and give the domains of their closures in
\cref{sec:normal-form}.

On \(\mathbb C_X^2\), the matrices \(\bet{X},\alp{X}\) are Hermitian
involutions satisfying \(\bet{X}\alp{X}+\alp{X}\bet{X}=0\).
Each acts as the identity on the other tensor factor. Fix a unitary
\(J_{AB}:\mathbb C_B^2\to\mathbb C_A^2\) with
\(J_{AB}\alpha^\mu_{(B)}J_{AB}^{-1}=\alpha^\mu_{(A)}\) for \(\mu=0,1\),
and set \(J=J_{AB}\otimes I_S\). For a single system,
\(\alp{X}\hat p_X\) is a direct sum of signed momentum operators in a basis
diagonalizing \(\alp{X}\). Its self-adjoint domain is \(H^1(\mathbb R;\mathbb C_X^2)\). Adding the bounded Hermitian matrix \(m_X\bet{X}\) preserves
self-adjointness on that domain and the Schwartz core~\cite{ReedSimon1975}.

\subsection{Parity-exchange and the controlled translation}\label{sec:qrf-map}

The position-type map uses the canonical transformation of
Giacomini, Castro-Ruiz and Brukner~\cite[Eqs.~(1a)--(2)]{GCB2019}.
In spinor bases matched by \(J_{AB}\), the parity-exchange unitary
\(P_{AB}:\cH^{(A)}_{BS}\to\cH^{(B)}_{AS}\) acts on generalized momentum
kets by
\begin{equation}\label{def:PAB}
 P_{AB}\bigl(|p,\sigma\rangle_B\otimes|k,\rho\rangle_S\bigr)
   =|-p,\sigma\rangle_A\otimes|k,\rho\rangle_S .
\end{equation}
It changes the frame label and reverses the corresponding spatial
coordinate. Its spinor action is the chosen identification \(J\).
Spacetime parity of a Dirac field would require specifying a representation
of that spatial reflection on the field. Here
\begin{align}
 P_{AB}\hat x_BP_{AB}^{-1}&=-\hat q_A,&
 P_{AB}\hat p_BP_{AB}^{-1}&=-\hat\pi_A,\label{eq:PAB-can}\\
 P_{AB}\hat x_SP_{AB}^{-1}&=\hat q_S,&
 P_{AB}\hat p_SP_{AB}^{-1}&=\hat\pi_S.\label{eq:PAB-S}
\end{align}
The full change of perspective is
\begin{equation}\label{def:SAB}
 \SAtoB=P_{AB}\exp(\ii\hat x_B\hat p_S).
\end{equation}
The factors \(\hat x_B,\hat p_S\) strongly commute. Their self-adjoint
product is the joint spectral multiplier \(x_B k_S\) in the partial Fourier
representation in \(x_S\), on its maximal multiplication domain.

\subsubsection{The shear and its commutators}\label{app:bch}

\begin{lemma}[Exact canonical action]\label{lem:exact-action}
On \(\cD_{\rm nr}\),
\begin{align}
 \SAtoB\hat x_B\SAtoB^{-1}&=-\hat q_A,&
 \SAtoB\hat x_S\SAtoB^{-1}&=\hat q_S-\hat q_A,\label{eq:pos-action}\\
 \SAtoB\hat p_B\SAtoB^{-1}&=-(\hat\pi_A+\hat\pi_S),&
 \SAtoB\hat p_S\SAtoB^{-1}&=\hat\pi_S.\label{eq:mom-action}
\end{align}
\end{lemma}

\begin{proof}
Put \(A_0=\ii\hat x_B\hat p_S\). In partial Fourier coordinates,
\(e^{tA_0}\) multiplies by \(e^{\ii t x_B k_S}\), so that
\[
 (e^{tA_0}\psi)(x_B,x_S)=\psi(x_B,x_S+t x_B).
\]
This shear has unit Jacobian. Both it and its inverse preserve Schwartz
space. There \(A_0=x_B\partial_{x_S}\), and the product rule gives
\[
 [A_0,\hat x_S]=\hat x_B,\qquad [A_0,\hat p_B]=-\hat p_S,
 \qquad [A_0,\hat x_B]=[A_0,\hat p_S]=0 .
\]
The last two identities make both second nested commutators zero.
Differentiating the shear gives the exact conjugates
\(\hat x_S+t\hat x_B\) and \(\hat p_B-t\hat p_S\), while \(\hat x_B\)
and \(\hat p_S\) are fixed. At \(t=1\), applying \(P_{AB}\) gives
\eqref{eq:pos-action}--\eqref{eq:mom-action} and the wave-function action
\begin{equation}\label{eq:canonical-wavefunction}
 (\SAtoB\psi)(q_A,q_S)=J\psi(-q_A,q_S-q_A).
\end{equation}
The paired commutators of the images are
\([-\hat q_A,-(\hat\pi_A+\hat\pi_S)]=\ii I\) and
\([\hat q_S-\hat q_A,\hat\pi_S]=\ii I\). The mixed commutators vanish.
\end{proof}

\begin{corollary}[Momentum of the probe in the new coordinates]\label{cor:false-rule}
The target pair \((\hat q_S,\hat\pi_S)\) pulls back to
\((\hat x_S-\hat x_B,\hat p_S)\). The difference of the two source momenta
transforms as
\begin{equation}\label{eq:canonical-difference}
 \SAtoB(\hat p_S-\hat p_B)\SAtoB^{-1}=\hat\pi_A+2\hat\pi_S .
\end{equation}
\end{corollary}
\begin{proof}
Invert \eqref{eq:pos-action} and \eqref{eq:mom-action} for the target
pair. Subtracting the momentum identities gives
\eqref{eq:canonical-difference}. In the source variables,
\([\hat x_S-\hat x_B,\hat p_S-\hat p_B]=2\ii I\).
\end{proof}
The specified change of both coordinate pairs fixes this momentum
assignment. The external Hilbert space in perspective \(A\) contains
momenta for \(B\) and \(S\).

\section{First-order generators and the separated Dirac ansatz}\label{sec:normal-form}

\subsection{Coefficient transformation and closed domains}

Write \(\Gamma(M)=J M J^{-1}\) for a spinor matrix on
\(\mathfrak S^{(A)}_{BS}\). The shear acts on spatial coordinates, so
\(\SAtoB M\SAtoB^{-1}=\Gamma(M)\). In particular
\(\Gamma(\alpha^\mu_{(B)})=\alpha^\mu_{(A)}\) and
\(\Gamma(\alpha^\mu_{(S)})=\alpha^\mu_{(S)}\).
Define the following two classes on their respective Schwartz domains.
\begin{align}
 H^{(A)}&=M_B\hat p_B+M_S\hat p_S+N\in\mathfrak F^{(A)},\label{eq:first-order-source-class}\\
 H^{(B)}&=\widetilde M_A\hat\pi_A+\widetilde M_S\hat\pi_S+\widetilde N
               \in\mathfrak F^{(B)}.\label{eq:first-order-target-class}
\end{align}
All three coefficients are arbitrary constant matrices on the respective
spinor space and preserve the test domain. In Fourier coordinates the
source expression has symbol \(h(k)=k_B M_B+k_S M_S+N\).
Its closure is the maximal multiplication operator with domain
\begin{equation}\label{eq:canonical-graph-domain}
 D_h=\bigl\{f\in L^2(\mathbb R^2;\mathfrak S^{(A)}_{BS}) :
                       h(\cdot)f(\cdot)\in L^2\bigr\}.
\end{equation}
The position-space domain is \(\mathcal F^{-1}D_h\), where \(\mathcal F\)
is the unitary spatial Fourier transform with phase \(e^{-\ii k\cdot x}\).
The same description applies to the target.

Indeed, an almost everywhere convergent subsequence in both coordinates
of a convergent graph sequence gives closedness of the maximal multiplier.
Truncating \(f\) to momentum balls approximates \((f,hf)\) in the graph
norm. On a fixed, slightly larger ball, smooth compactly supported
mollifications converge in \(L^2\), and \(\sup\|h\|\) on that ball also
controls the multiplier error. This gives a Schwartz core and allows for
cancellations between the two derivative terms. For Hermitian
coefficients the multiplier is symmetric and both pointwise resolvents
\((h(k)\pm\ii I)^{-1}\) have norm at most one. They give surjectivity of
\(h\pm\ii I\) on the maximal domain, hence self-adjointness.

\begin{theorem}[Canonical normal form]\label{thm:first-order-normal-form}
For every \(H^{(A)}\) in \eqref{eq:first-order-source-class},
\begin{equation}\label{eq:first-order-normal-form}
 \SAtoB H^{(A)}\SAtoB^{-1}
 =-\Gamma(M_B)\hat\pi_A
   +\bigl(\Gamma(M_S)-\Gamma(M_B)\bigr)\hat\pi_S+\Gamma(N)
\end{equation}
on \(\cD_{\rm nr}\). The same unitary maps the source graph domain onto
the target graph domain and conjugates the closures.
\end{theorem}
\begin{proof}
Conjugate each matrix by \(J\), substitute \eqref{eq:mom-action}, and
collect the two momentum coefficients. Equation~\eqref{eq:canonical-wavefunction}
maps the Schwartz domain onto itself. Taking the closure of both
graphs thus gives the domain statement.
\end{proof}

\begin{lemma}[Independence of the first-order coefficients]\label{lem:momentum-coeff-independence}
If \(A\hat\pi_A+B\hat\pi_S+C=0\) on the target Schwartz domain for constant
spinor matrices \(A,B,C\), then \(A=B=C=0\).
\end{lemma}
\begin{proof}
Choose \(\chi\in C_c^\infty(\mathbb R^2)\) equal to one near the origin.
For a constant spinor \(v\), apply the expression to \(\chi v\),
\(\ii q_A\chi v\) and \(\ii q_S\chi v\). Each output is continuous and
vanishes in \(L^2\), so it vanishes everywhere. At the origin the three
values are \(Cv,Av,Bv\). Varying \(v\) gives the result.
\end{proof}

\begin{corollary}[Matching two prescribed expressions]\label{cor:coefficient-relations}
For \(H^{(A)}\) and \(H^{(B)}\) in
\eqref{eq:first-order-source-class}--\eqref{eq:first-order-target-class},
\(H^{(B)}=\SAtoB H^{(A)}\SAtoB^{-1}\) if and only if
\begin{equation}\label{eq:coefficient-relations-forward}
 \widetilde M_A=-\Gamma(M_B),\quad
 \widetilde M_S=\Gamma(M_S)-\Gamma(M_B),\quad \widetilde N=\Gamma(N).
\end{equation}
Each target has a unique source in \(\mathfrak F^{(A)}\), given by
\begin{equation}\label{eq:coefficient-relations-inverse}
 M_B=-\Gamma^{-1}(\widetilde M_A),\quad
 M_S=\Gamma^{-1}(\widetilde M_S-\widetilde M_A),\quad N=\Gamma^{-1}(\widetilde N).
\end{equation}
\end{corollary}
\begin{proof}
Subtract the target expression from \eqref{eq:first-order-normal-form}.
By \cref{lem:momentum-coeff-independence} the difference vanishes exactly
when its three coefficients vanish. Solving these equations with the
invertible map \(\Gamma\) gives \eqref{eq:coefficient-relations-inverse}.
\end{proof}

The action on the two momenta and on constant matrices determines the
action on the entire first-order class. Any change of perspective with
these same actions on the common domain therefore gives
\eqref{eq:first-order-normal-form}.

\subsection{Separated kinetic terms}\label{sec:non-tautological-content}

For real \(c_B,c_S,d_B,d_S\), consider the separated source
\begin{equation}\label{eq:separated-source-revisited}
 H^{(A)}_{\rm sep}=c_B\alp{B}\hat p_B+c_S\alp{S}\hat p_S
                   +d_Bm_B\bet{B}+d_Sm_S\bet{S}.
\end{equation}
Here each momentum is multiplied by a matrix on its own particle's
spinor factor. The normal form gives
\begin{equation}\label{eq:separated-transformed}
 \SAtoB H^{(A)}_{\rm sep}\SAtoB^{-1}
 =-c_B\alp{A}\hat\pi_A+
   \bigl(c_S\alp{S}-c_B\alp{A}\bigr)\hat\pi_S
   +d_Bm_B\bet{A}+d_Sm_S\bet{S}.
\end{equation}

\begin{lemma}[Independence of the spinor factors]\label{lem:spinor-independence}
If \(M_A\) and \(M_S\) are nonscalar matrices on \(\mathbb C_A^2\) and
\(\mathbb C_S^2\), respectively, then \(M_A\otimes I_S\) and
\(I_A\otimes M_S\) are linearly independent on the tensor product.
\end{lemma}
\begin{proof}
Taking the partial trace over \(S\) in
\(a(M_A\otimes I_S)+b(I_A\otimes M_S)=0\) gives
\(2aM_A+b\operatorname{tr}(M_S)I_A=0\). Since \(M_A\) is nonscalar,
\(a=0\), and then \(b=0\) because \(M_S\ne0\). Both Clifford matrices
are nonscalar since they are invertible and anticommute.
\end{proof}

\begin{corollary}[Obstruction to a separated Dirac form]\label{cor:nogo-separated}
The coefficient of \(\hat\pi_S\) in \eqref{eq:separated-transformed} acts
on the probe factor alone if and only if \(c_B=0\). For a prescribed
separated target with kinetic coefficients \(c_A\alp{A},c'_S\alp{S}\)
and mass term \(d_A m_A\bet{A}+d'_S m_S\bet{S}\), equality holds exactly
when
\begin{equation}\label{eq:separated-matching}
 c_A=c_B=0,\qquad c'_S=c_S,\qquad d_A m_A=d_B m_B,\qquad d'_S=d_S.
\end{equation}
The probe kinetic coefficient \(c_S\) may be nonzero.
\end{corollary}
\begin{proof}
If the probe momentum coefficient equals \(I_A\otimes T\), then
\(-c_B\alp{A}\otimes I_S=I_A\otimes(T-c_S\alp{S})\), with the matrices
on the right written on \(\mathbb C_S^2\). The partial trace over
\(S\) makes \(-2c_B\alp{A}\) a scalar matrix, so \(c_B=0\). The converse
follows from \eqref{eq:separated-transformed}. For the prescribed target,
\cref{lem:momentum-coeff-independence} gives \(c_A=0\), \(c'_S=c_S\)
and equality of the mass terms. By \cref{lem:spinor-independence} the
two mass coefficients agree separately, giving \eqref{eq:separated-matching}
since \(m_S>0\). Substitution proves sufficiency.
\end{proof}

More generally, if the source probe coefficient is local to \(S\), a
nonscalar frame-local \(M_B\) contributes \(-\Gamma(M_B)\) to the target
probe coefficient. The same partial-trace argument precludes absorbing it
into any probe-local matrix. For the Dirac choice, changing masses or
rescaling kinetic coefficients preserves the obstruction whenever
\(c_B\ne0\).

\subsection{Source representative of a separated target}

Prescribe the target
\begin{equation}\label{eq:normal-form-target-dirac}
 H_D^{(B)}=\alp{A}\hat\pi_A+m_A\bet{A}
            +\alp{S}\hat\pi_S+m_S\bet{S}.
\end{equation}

\begin{corollary}[Unique source for the Dirac target]\label{cor:corrected-generator-normal-form}
The unique source in \(\mathfrak F^{(A)}\) that conjugates to
\eqref{eq:normal-form-target-dirac} is
\begin{equation}\label{eq:normal-form-corrected-source}
 \widetilde H_D^{(A;B)}
   =-\alp{B}(\hat p_B+\hat p_S)+m_A\bet{B}
        +\alp{S}\hat p_S+m_S\bet{S}.
\end{equation}
The closures are self-adjoint, and
\(\Dom(\overline{\widetilde H_D^{(A;B)}})
    =\SAtoB^{-1}\Dom(\overline{H_D^{(B)}})\).
\end{corollary}
\begin{proof}
The inverse relations \eqref{eq:coefficient-relations-inverse} give
\(M_B=-\alp{B}\), \(M_S=\alp{S}-\alp{B}\), and
\(N=m_A\bet{B}+m_S\bet{S}\). Thus the source term
\(-\alp{B}\hat p_B\) produces \(+\alp{A}\hat\pi_S\) alongside
\(+\alp{A}\hat\pi_A\). The term \(-\alp{B}\hat p_S\) cancels the
first contribution. Its coefficient and sign are fixed by the target.
The mass \(m_A\) multiplies \(\bet{B}\) because \(J\) transports this
source spinor matrix to \(\bet{A}\). Hermiticity and
\cref{thm:first-order-normal-form} give the statement about the closures.
\end{proof}

For a general target, \eqref{eq:coefficient-relations-inverse} gives
\(M_S=0\) exactly when \(\widetilde M_S=\widetilde M_A\).
For example, the target triple \((X,X,0)\) with \(X=\alp{A}\) already
couples the frame matrix to both momenta. Its source triple is
\((-\Gamma^{-1}(X),0,0)\).

\section{Rapidity-controlled boosts and energy--momentum}\label{sec:rapidity-boosts}

A massive particle's rapidity provides an orientation coordinate for the connected boost group \(SO^+(1,1)\simeq(\mathbb R,+)\). We fix its sign convention using the positive-energy mass shell, then allow an arbitrary Poincar\'e representation for the probe.

\subsection{The mass shell and the boost convention}

For \(m>0\), write \(p(a)=m(\cosh a,\sinh a)\). The invariant measure is \(\dd p^1/(2p^0)=\dd a/2\). Absorbing the factor \(1/\sqrt{2}\) into the rapidity amplitude gives the scalar one-particle space \(\cH_m^{\rm rap}=L^2(\mathbb R,\dd a)\) with
\[
 (P^\mu f)(a)=p^\mu(a)f(a),\qquad (T(t)f)(a)=f(a-t).
\]
Each multiplier acts on \(\{f\in\cH_m^{\rm rap}:p^\mu f\in\cH_m^{\rm rap}\}\). The group \(T(t)=e^{-\ii t K^{\rm reg}}\) has generator \(K^{\rm reg}=-\ii\partial_a\) on \(H^1(\mathbb R)\). This is the boost restriction of the massive scalar representation in the Wigner--Mackey construction~\cite{Wigner1939,Mackey1952,Mackey1953}.

Let the probe carry a strongly continuous unitary representation of the connected \(1+1\)-dimensional Poincar\'e group on \(\cH_S\). Write \(U_S(t)\) for its boosts and \(F_S\) for the joint spectral measure of its strongly commuting translation generators \(P_S^0,P_S^1\). We use
\[
 \Lambda_t=\begin{pmatrix}\cosh t&\sinh t\\ \sinh t&\cosh t\end{pmatrix},
 \qquad p\cdot y=p^0y^0-p^1y^1.
\]
Our \(\Lambda_t\) is the boost with parameter \(-t\) in Eq.~(21) of~\cite{Apadula2024}.
With \(V(y)=\int e^{\ii p\cdot y}F_S(\dd p)\), the group law gives \(U_S(t)^{-1}V(y)U_S(t)=V(\Lambda_{-t}y)\). Since \(p\cdot\Lambda_{-t}y=(\Lambda_t p)\cdot y\), uniqueness of the Fourier transforms of the scalar spectral measures and polarization give
\[
 U_S(t)^{-1}F_S(\Delta)U_S(t)=F_S(\Lambda_{-t}\Delta).
\]
Thus on the maximal spectral domains,
\begin{equation}\label{eq:ordinary-lorentz}
 U_S(t)^{-1}P_S^\mu U_S(t)
   =(\Lambda_t P_S)^\mu
   :=\int_{\mathbb R^2}(\Lambda_t p)^\mu F_S(\dd p).
\end{equation}
On the dense space \(\cD_S=\cH_S^\infty\) of smooth vectors for the Poincar\'e representation, the right side is the ordinary linear combination of the two generators. The group and the derived Lie algebra preserve \(\cD_S\). In the scalar realization \eqref{eq:ordinary-lorentz} reads \(T(t)^{-1}M_{p^\mu(s)}T(t)=M_{p^\mu(s+t)}\), where \(M_g\) denotes multiplication by \(g\).

\subsection{Rapidity control and spectral domains}

On \(\cH_B^{\rm rap}=L^2(\mathbb R,\dd a)\), let \(\hat a_B=M_a\) and denote its spectral measure by \(E_B\). The frame velocity is \(\hat v_B=\tanh(\hat a_B)\). Its spectrum is \([-1,1]\), the closed essential range of \(\tanh\). Indeed, each open interval meeting \((-1,1)\) has preimage of positive measure, and every level set has measure zero. Thus the velocity has no eigenvalues, including at the endpoints. Its Lorentz factor is the unbounded multiplier
\[
 \Gamma_B=(I-\hat v_B^2)^{-1/2}=\cosh(\hat a_B),\qquad
 \Dom(\Gamma_B)=\{f\in L^2(\mathbb R):\cosh(a)f(a)\in L^2(\mathbb R)\}.
\]

\begin{definition}[Finite-rapidity invariant domain]\label{def:finite-rapidity-domain}
Let \(J_n=E_B([-n,n])\otimes F_S([-n,n]^2)\) and set
\[
  \cD_{\rm Lor}=\bigcup_{n\ge1}\Ran J_n .
\]
Each range contains all square-integrable sections with the indicated control and momentum supports.
\end{definition}

\begin{definition}[Controlled Lorentz boost]\label{def:controlled-lorentz}
In \(\cH_B^{\rm rap}\otimes\cH_S=L^2(\mathbb R,\dd a;\cH_S)\), define
\begin{equation}\label{eq:direct-integral-boost}
 \LorB=\int_{\mathbb R}E_B(\dd a)\otimes U_S(-a),\qquad
 (\LorB\Psi)(a)=U_S(-a)\Psi(a).
\end{equation}
\end{definition}

\begin{proposition}[Unitarity]\label{prop:unitary-controlled-boost}
The controlled boost is unitary, with inverse \(\LorB^{-1}=\int E_B(\dd a)\otimes U_S(a)\).
\end{proposition}
\begin{proof}
Strong continuity gives a strongly measurable field of unitaries. Each fiber preserves the norm, and multiplication by \(U_S(a)\) inverts \eqref{eq:direct-integral-boost} on every fiber.
\end{proof}

For the scalar massive probe, \((\LorB\Psi)(a,s)=\Psi(a,s+a)\). For almost every control rapidity with positive fiber norm and finite first absolute moment, the substitution \(u=s+a\) takes the conditional mean of probe rapidity from \(s_0(a)\) to \(s_0(a)-a\). For a product input the initial mean is independent of \(a\). A comoving input \(h(a)g(s-a)\) with \(|g|^2\) centered at zero has output \(h(a)g(s)\), centered at zero in each occupied fiber.

The same translation explains the use of full cutoff ranges in \cref{def:finite-rapidity-domain}. A nonzero product of smooth compactly supported factors \(f(a)g(s)\) becomes \(f(a)g(s+a)\). Distinct translates of \(g\) are linearly independent. Indeed, any finite relation in \(L^2\) holds pointwise by continuity. If \(a_0\) is the smallest shift with nonzero coefficient, choose \(s+a_0\) in the nonzero set of \(g\) close enough to its supremum that all larger shifts give zero. This contradicts the relation. On any positive-measure set of control rapidities where \(f\) is nonzero, the output fibers span an infinite-dimensional space even after a null set is discarded. A finite sum of simple tensors would have its fibers in a fixed finite-dimensional space almost everywhere.

\begin{theorem}[Operator-valued Lorentz transformation]\label{thm:operator-lorentz}
With joint spectral calculus for the linear combination,
\begin{equation}\label{eq:operator-lorentz}
 \LorB(I_B\otimes P_S^\mu)\LorB^{-1}
   =\int_{\mathbb R}E_B(\dd a)\otimes(\Lambda_aP_S)^\mu .
\end{equation}
The inverse conjugation replaces \(a\) by \(-a\). For either sign the maximal domain is
\[
 \left\{\Psi:\int_{\mathbb R\times\mathbb R^2}
       |(\Lambda_{\pm a}p)^\mu|^2\,\dd\mu_\Psi(a,p)<\infty\right\},
 \qquad
 \mu_\Psi(D)=\langle\Psi,(E_B\otimes F_S)(D)\Psi\rangle .
\]
The space \(\cD_{\rm Lor}\) is a common invariant core for these operators and the untransformed components \(I_B\otimes P_S^\mu\). The unitaries \(\LorB^{\pm1}\) map it onto itself.
\end{theorem}

\begin{proof}
The fiber at \(a\) is \(U_S(-a)P_S^\mu U_S(a)\), which by \eqref{eq:ordinary-lorentz} acts as \((\Lambda_aP_S)^\mu\) on its transported domain. For a Borel set \(D\) with section \(D_a=\{p:(a,p)\in D\}\), the product spectral projection acts by \(((E_B\otimes F_S)(D)\Psi)(a)=F_S(D_a)\Psi(a)\) almost everywhere. This follows first on rectangles, then on Borel sets by a monotone-class argument. Hence \(\mu_\Psi(D)=\int\|F_S(D_a)\Psi(a)\|^2\dd a\). Spectral truncation of the real multiplier now gives \eqref{eq:operator-lorentz} and the stated domain for each sign.

The projections \(J_n\) increase strongly to the identity and commute with these multipliers. For any vector in a graph domain, truncation by \(J_n\) therefore converges in graph norm. On each cutoff the symbols are bounded and preserve spectral support. For \(|a|\le n\), both \(\Lambda_{\pm a}[-n,n]^2\) are contained in \([-ne^n,ne^n]^2\). Spectral covariance then gives invariance of the union under both boosts.
\end{proof}

\begin{corollary}[Invariance of the mass Casimir]\label{cor:mass-casimir}
Let \(q(p)=(p^0)^2-(p^1)^2\) and \(Q_S=\int q(p)F_S(\dd p)\). Then \(\LorB(I_B\otimes Q_S)\LorB^{-1}=I_B\otimes Q_S\) as self-adjoint operators on the maximal domain \(\{\Psi:\int|q(p)|^2\dd\mu_\Psi(a,p)<\infty\}\).
\end{corollary}
\begin{proof}
The transformed symbol is \(q(\Lambda_a p)=q(p)\) in every fiber. The spectral operator and its domain are therefore unchanged. On \(\cD_{\rm Lor}\) it acts by the difference of the two squared components. The spectral domain is determined by integrability of \(|q|^2\) alone, so the two squared components need not be defined separately.
\end{proof}

\begin{remark}[Mass sectors]
On an irreducible massive Wigner representation \(Q_S=m_S^2 I\). In a representation containing several masses, or in an auxiliary off-shell representation, the Casimir can be nonconstant. Each of its spectral subspaces is preserved.
\end{remark}

\section{Covariance of Dirac spinors under ordinary and controlled boosts}
\label{sec:lorentz-qrf-dirac}

The Hamiltonian \(H_D=\alpha^1P^1+\alpha^0m\) describes evolution along a chosen time direction. The spacetime Dirac operator acts on two-component fields. The spinor components transform under a finite-dimensional representation, while the one-particle boost acts unitarily on physical solutions~\cite{Straumann2008,Thaller1992}. We derive the field transformation here and identify its unitary action on positive-energy solutions in \cref{prop:dirac-packets}.

\subsection{The spinor action}

For \(g=\operatorname{diag}(1,-1)\), choose
\[
 \{\gamma^\mu,\gamma^\nu\}=2g^{\mu\nu}I,\qquad
 (\gamma^0)^\dagger=\gamma^0,\qquad (\gamma^1)^\dagger=-\gamma^1.
\]
We take \(\alpha^0=\gamma^0\) and \(\alpha^1=\gamma^0\gamma^1\) here and in the mass-shell construction. Multiplying the Dirac equation by \(\gamma^0\) gives the Cauchy Hamiltonian in \eqref{eq:free-dirac-hamiltonian}. Define
\begin{equation}\label{eq:spin-representation}
 \Sigma_{\rm sp}(a)=\exp\!\left(\tfrac a2\gamma^0\gamma^1\right).
\end{equation}
This smooth representation satisfies \(\Sigma_{\rm sp}(a+b)=\Sigma_{\rm sp}(a)\Sigma_{\rm sp}(b)\) and \(\Sigma_{\rm sp}(a)^{-1}=\Sigma_{\rm sp}(-a)\). Its derivative at zero is \(\alpha^1/2\). Since \(\alpha^1\) is Hermitian and anticommutes with \(\gamma^0\), one has \(\Sigma_{\rm sp}(a)^\dagger\gamma^0\Sigma_{\rm sp}(a)=\gamma^0\). Using \((\alpha^1)^2=I\) to expand \eqref{eq:spin-representation} gives
\begin{equation}\label{eq:gamma-covariance}
 \Sigma_{\rm sp}(a)^{-1}\gamma^\mu\Sigma_{\rm sp}(a)
   =(\Lambda_a)^\mu{}_{\nu}\gamma^\nu.
\end{equation}
For \(\gamma^0=\sigma_1\), \(\gamma^1=-\ii\sigma_2\), the boost is \(\operatorname{diag}(e^{a/2},e^{-a/2})\), which exhibits the change in ordinary Euclidean component norms.

On \(\mathcal E_{\rm Dirac}=C_c^\infty(\mathbb R^{1,1};\mathbb C^2)\) let \(D_m=\ii\gamma^\mu\partial_\mu-m\) and set
\begin{equation}\label{eq:covariant-spinor-action}
 (W_m(a)\psi)(x)=\Sigma_{\rm sp}(a)\psi(\Lambda_{-a}x).
\end{equation}

\begin{lemma}[Off-shell Lorentz covariance]\label{lem:ordinary-dirac-covariance}
For each \(a\), \(W_m(a)\) is a linear automorphism of \(\mathcal E_{\rm Dirac}\), and on this space
\begin{equation}\label{eq:ordinary-dirac-intertwining}
 D_m W_m(a)=W_m(a)D_m.
\end{equation}
\end{lemma}
\begin{proof}
The linear diffeomorphism \(x\mapsto\Lambda_{-a}x\) preserves smoothness and compactness of support, and \(W_m(-a)\) gives the inverse. The chain rule gives the derivative factor \((\Lambda_{-a})^\nu{}_{\mu}\). Moving \(\Sigma_{\rm sp}(a)\) to the left of \(\gamma^\mu\) gives \((\Lambda_a)^\mu{}_{\rho}\gamma^\rho\) by \eqref{eq:gamma-covariance}. The two Lorentz matrices contract to \(\delta^\nu{}_{\rho}\), proving \eqref{eq:ordinary-dirac-intertwining}.
\end{proof}

\subsection{Rapidity-controlled action on tests}

On \(\mathcal E_{\rm ctrl}=C_c^\infty(\mathbb R_a\times\mathbb R^{1,1};\mathbb C^2)\) the fiberwise action of \(W_m(-a)\) is
\begin{equation}\label{eq:controlled-spinor-action}
 (\mathbb W_{B\triangleright S}\Psi)(a,x)=\Sigma_{\rm sp}(-a)\Psi(a,\Lambda_a x).
\end{equation}
This gives the meaning of \(\int E_B(\dd a)\otimes W_m(-a)\) on spinor tests.

\begin{theorem}[Controlled covariance of the Dirac equation]\label{thm:controlled-dirac-covariance}
The map \(\mathbb W_{B\triangleright S}\) is a linear automorphism of \(\mathcal E_{\rm ctrl}\). The fiberwise Dirac operator satisfies
\[
 (I_a\otimes D_m)\mathbb W_{B\triangleright S}
   =\mathbb W_{B\triangleright S}(I_a\otimes D_m)
 \quad\text{on }\mathcal E_{\rm ctrl}.
\]
\end{theorem}
\begin{proof}
The substitution \((a,x)\mapsto(a,\Lambda_a x)\) is a smooth diffeomorphism with inverse \((a,x)\mapsto(a,\Lambda_{-a}x)\). Thus it preserves the compactness of joint support, on which the smooth spin matrices are bounded. The inverse of \eqref{eq:controlled-spinor-action} acts by \(\Sigma_{\rm sp}(a)\Psi(a,\Lambda_{-a}x)\). The derivatives in \(D_m\) act only on \(x\), so \cref{lem:ordinary-dirac-covariance} at \(-a\) gives the stated identity for each \(a\).
\end{proof}

\begin{remark}[The physical inner product]
Here covariance is an identity on spacetime tests. The Hilbert-space actions of \cref{prop:unitary-controlled-boost,thm:dirac-on-shell-qrf} use respectively the unitary probe representation and the physical Dirac inner product.
\end{remark}

\section{Changing between two ideal rapidity frames}
\label{sec:lorentz-qrf}

A common boost shifts both frame rapidities. Their difference survives the
reduction and becomes the orientation of one frame as seen from the other.
Integrating along the common boost orbit removes one rapidity. The choice of which frame is brought to rest determines how the probe transforms under that integral.

\subsection{The boost constraint and the physical form}

Realize the ideal frames on
\(\cH_A^{\rm rap}=L^2(\mathbb R,\dd a)\) and
\(\cH_B^{\rm rap}=L^2(\mathbb R,\dd b)\). Their regular representations
act by translation, \((T_X(\omega)f)(s)=f(s-\omega)\).
Let \(U_S(\omega)=e^{-\ii\omega K_S}\) be a strongly continuous unitary
representation of the boost group on \(\cH_S\). On
\[
  \cH_{\rm kin}=\cH_A^{\rm rap}\otimes\cH_B^{\rm rap}\otimes\cH_S
      \simeq L^2(\mathbb R^2,\dd a\,\dd b;\cH_S)
\]
the simultaneous boost is
\begin{equation}\label{eq:two-frame-global-action}
\begin{aligned}
  U_{\rm glob}(\omega)&=T_A(\omega)\otimes T_B(\omega)\otimes U_S(\omega),\\
  (U_{\rm glob}(\omega)\psi)(a,b)&=U_S(\omega)\psi(a-\omega,b-\omega).
\end{aligned}
\end{equation}
Use the dense test space
\(
  \Phi=C_c^\infty(\mathbb R^2)\odot\cD_S
\),
where \(\cD_S\) is the space of smooth boost vectors. The smooth
Poincar\'e vectors of \cref{sec:rapidity-boosts} also suffice when that
representation is given. Both choices are dense and invariant under
\(U_S(\omega)\) and \(K_S\). Differentiating the group action on each
elementary test gives the restriction of its Stone generator,
\[
  (K_{\rm tot}\varphi)(a,b)
  =-\ii(\partial_a+\partial_b)\varphi(a,b)+K_S\varphi(a,b).
\]
In particular, \(U_{\rm glob}(\omega)\Phi=\Phi\) and
\(K_{\rm tot}\Phi\subset\Phi\).

For \(\psi,\varphi\in\Phi\), the physical form and the associated linear
functional of \(\varphi\) are
\begin{align}
  (\psi,\varphi)_{\rm phys}
    &:=\int_{\mathbb R}\langle\psi,U_{\rm glob}(\omega)\varphi\rangle_{\rm kin}
        \,\dd\omega,\label{eq:two-frame-physical-form}\\
  \eta(\psi)[\varphi]&:=(\psi,\varphi)_{\rm phys}.\label{eq:rigging-functional}
\end{align}
The inner product is antilinear in \(\psi\). For a continuous test
\(\varphi\) supported in a fixed compact set \(D\), the integrand in
\eqref{eq:two-frame-physical-form} vanishes unless \(\omega\) lies in
the compact difference of the first-coordinate projections of
\(\supp\psi\) and \(D\). Its absolute value is bounded by
\(\|\psi\|_{L^1}\sup_D\|\varphi\|\). Thus the group average converges
absolutely and extends \(\eta(\psi)\) continuously to
\(C_c(\mathbb R^2;\cH_S)\) with its inductive-limit topology.
Translation invariance of \(\dd\omega\) gives
\(\eta(\psi)[U_{\rm glob}(t)\varphi]=\eta(\psi)[\varphi]\).
For \(\varphi\in\Phi\), the difference quotients of \(U_{\rm glob}(t)\varphi\) at \(t=0\) converge
uniformly on a common compact support to \(-\ii K_{\rm tot}\varphi\), by
smoothness of the scalar tests and norm differentiability of the probe
orbits. Applying the continuous functional gives the weak constraint
\begin{equation}\label{eq:weak-boost-constraint}
  \eta(\psi)[K_{\rm tot}\varphi]=0 .
\end{equation}
A choice of physical observable \(*\)-algebra would also be required for a full treatment by refined algebraic quantization.

\subsection{Reduction in the two relative rapidities}

In the perspective of \(A\) write \(r=b-a\), and in that of \(B\) write
\(c=a-b=-r\). The two reductions integrate along the same boost orbit
with the probe vector expressed in the respective frame.
\begin{align}
 (R_A\psi)(r)&=\int_{\mathbb R} U_S(-a)\psi(a,a+r)\,\dd a,
     \label{eq:RA-two-frame}\\
 (R_B\psi)(c)&=\int_{\mathbb R} U_S(-b)\psi(b+c,b)\,\dd b.
     \label{eq:RB-two-frame}
\end{align}
For \(\psi\in\Phi\) the integrands are norm continuous. Compact support in
\((a,b)\) gives both a common compact interval for each Bochner integral
and compact support of its continuous output in the relative rapidity. On an
elementary test \(\varphi(a,b)=\chi(a,b)s\), the integrand of
\((R_AK_{\rm tot}\varphi)(r)\) is the derivative of
\(-\ii\chi(a,a+r)U_S(-a)s\) with respect to \(a\). Its integral vanishes
for every \(r\) because the primitive has compact support.

\begin{theorem}[Two-frame perspective-neutral reduction]\label{thm:two-frame-reduction}
For all \(\psi,\varphi\in\Phi\),
\begin{equation}\label{eq:two-frame-isometry}
 (\psi,\varphi)_{\rm phys}
  =\langle R_A\psi,R_A\varphi\rangle
  =\langle R_B\psi,R_B\varphi\rangle .
\end{equation}
The form is positive semidefinite with null space
\(\mathcal N=\Ker R_A=\Ker R_B\). On the completion
\(\cH_{\rm phys}\) of \(\Phi/\mathcal N\) in the induced norm, the two
reductions extend to unitaries
\begin{align}
 \overline R_A:\cH_{\rm phys}&\longrightarrow\cH_{BS}^{(A),\rm red}
       :=L^2(\mathbb R,\dd r;\cH_S),\label{eq:RA-unitary}\\
 \overline R_B:\cH_{\rm phys}&\longrightarrow\cH_{AS}^{(B),\rm red}
       :=L^2(\mathbb R,\dd c;\cH_S).\label{eq:RB-unitary}
\end{align}
\end{theorem}

\begin{proof}
Expand the first reduced inner product and move the unitary in its
first argument to its second. This gives
\[
 \langle R_A\psi,R_A\varphi\rangle
  =\int\dd r\,\dd a\,\dd a'\,
  \big\langle\psi(a,a+r),U_S(a-a')\varphi(a',a'+r)\big\rangle.
\]
The scalar integrand is bounded and compactly supported in all three
variables. Set \(\omega=a-a'\) and \(b=a+r\). The absolute Jacobian is one
and \(a'+r=b-\omega\), yielding \eqref{eq:two-frame-physical-form}.
Exchanging \(a\) and \(b\) proves the identity for \(R_B\). Consequently
both reductions descend to isometries on the same quotient.

To find their ranges, fix \(h\in C_c^\infty(\mathbb R)\), \(s\in\cD_S\),
and choose \(\chi_n\in C_c^\infty(\mathbb R)\) nonnegative of integral
one with support in \([-1/n,1/n]\). The tests
\(\psi_n(a,b)=\chi_n(a)h(b-a)s\) satisfy
\[
 \|R_A\psi_n-h(\cdot)s\|_{L^2}
 \leq \|h\|_{L^2}\sup_{|a|\leq 1/n}\|U_S(-a)s-s\|\longrightarrow0 .
\]
These elementary sections span a dense subspace for any probe Hilbert space. Indeed, Bochner \(L^2\) functions are
norm limits of square-integrable simple functions. Each term in a simple
function is an indicator of a finite-measure set times a vector.
Approximate the indicator in scalar \(L^2(\mathbb R)\) by smooth compactly
supported functions and the vector in norm by members of \(\cD_S\).
The identity \(\|g(\cdot)v\|_{L^2}=\|g\|_{L^2}\|v\|\) gives the desired
approximation term by term. Thus \(R_A\Phi\) is dense, and exchanging
the frame labels proves density for \(R_B\Phi\). Each isometry from
the completed quotient has closed range and is therefore onto.
\end{proof}

\subsection{The change of frame and its action on momentum}

\begin{definition}[Change between the fixed reductions]\label{def:lorentz-qrf-map}
Choose the zero-rapidity section for each frame and fix the phases of
the rapidity states. The change of perspective is
\begin{equation}\label{eq:lorentz-qrf-composition}
 \mathcal S^{\rm Lor}_{A\to B}=\overline R_B\,\overline R_A^{-1}
 :\cH_{BS}^{(A),\rm red}\longrightarrow\cH_{AS}^{(B),\rm red}.
\end{equation}
\end{definition}

\begin{theorem}[Change of rapidity frame]\label{thm:explicit-lorentz-qrf}
The unique unitary satisfying
\(\mathcal S^{\rm Lor}_{A\to B}\overline R_A=\overline R_B\) acts by
\begin{equation}\label{eq:explicit-lorentz-qrf}
 (\mathcal S^{\rm Lor}_{A\to B}\varphi)(c)
         =U_S(c)\varphi(-c)
 \qquad\text{for almost every }c .
\end{equation}
Equivalently, \(\mathcal S^{\rm Lor}_{A\to B}=
 P_{AB}^{\rm rap}\mathcal L_{B\triangleright S}^{(A)}\), where
\[
 (\mathcal L_{B\triangleright S}^{(A)}\varphi)(r)=U_S(-r)\varphi(r),
 \qquad (P_{AB}^{\rm rap}\chi)(c)=\chi(-c).
\]
Thus the probe is boosted in the source chart before the exchange of
frame labels reverses the relative-rapidity coordinate.
\end{theorem}

\begin{proof}
On tests, \(b=a-c\) gives
\[
 U_S(c)(R_A\psi)(-c)
 =\int U_S(c-a)\psi(a,a-c)\,\dd a
 =\int U_S(-b)\psi(b+c,b)\,\dd b=(R_B\psi)(c).
\]
The explicit map is isometric since the fibers are unitary and
reflection preserves Lebesgue measure. Agreement on the dense
range of \(R_A\) identifies it with \eqref{eq:lorentz-qrf-composition}.
Surjectivity of \(\overline R_A\) then forces uniqueness for the chosen
reductions. The coordinate reflection in the factorization exchanges the
frame labels and entails no physical parity action on a Dirac spinor.
\end{proof}

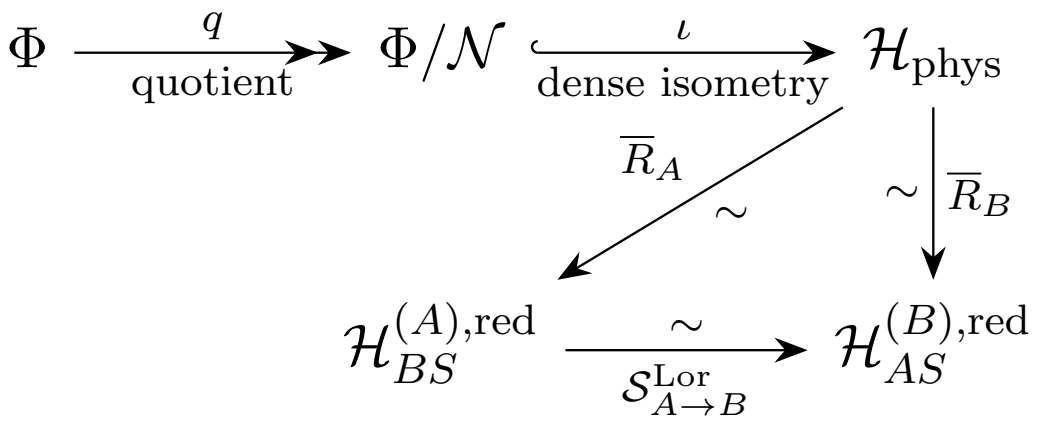
\begin{figure}[htbp]
\centering
\begin{tikzcd}[row sep=3.0em, column sep=4.2em]
  \Phi \arrow[r, two heads, "q", "\text{quotient}"'] &
  \Phi/\mathcal N \arrow[r, hook, "\iota", "\text{dense isometry}"'] &
  \cH_{\rm phys}
     \arrow[dl, "{\overline R_A}"', "\sim"]
     \arrow[d, "{\overline R_B}", "\sim"'] \\
  & \cH_{BS}^{(A),\rm red}
     \arrow[r, "{\mathcal S^{\rm Lor}_{A\to B}}"', "\sim"] &
  \cH_{AS}^{(B),\rm red}
\end{tikzcd}
\caption{The test reductions factor as \(R_X=\overline R_X\iota q\), where
\(q\) quotients by the null space \(\mathcal N\) and \(\iota\) embeds the
quotient densely in its completion. The three arrows marked \(\sim\) are unitary and satisfy
\(\mathcal S^{\rm Lor}_{A\to B}\overline R_A=\overline R_B\).}
\label{fig:fixed-reductions}
\end{figure}

\Cref{fig:fixed-reductions} shows how the comparison descends from the test space.

\begin{corollary}[Inverse change of frame]\label{cor:lorentz-qrf-inverse}
In the reverse direction,
\(
 ((\mathcal S^{\rm Lor}_{A\to B})^{-1}\chi)(r)=U_S(r)\chi(-r)
\)
for almost every \(r\).
\end{corollary}

For three frames with unitary reductions \(\overline R_A,\overline R_B,
\overline R_C\) from one physical Hilbert space, the same definition gives
\(\mathcal S_{B\to C}\mathcal S_{A\to B}=\mathcal S_{A\to C}\) by
cancellation of \(\overline R_B^{-1}\overline R_B\). This composition law
requires a common three-frame reduction, beyond the pair constructed here.

\begin{corollary}[Energy-momentum in the two perspectives]
\label{cor:reduced-energy-momentum-covariance}
Suppose the probe has translation generators \(P_S^0,P_S^1\) with joint
spectral measure \(F_S\) and boost covariance \eqref{eq:ordinary-lorentz}.
For \(z=r,c\), let
\[
 \cD_{\rm red}(z)=\bigcup_{n\ge1}
 \Ran\!\left(M_{\mathbf{1}_{[-n,n]}(z)}\otimes F_S([-n,n]^2)\right).
\]
Then \(\mathcal S^{\rm Lor}_{A\to B}\) carries \(\cD_{\rm red}(r)\) onto
\(\cD_{\rm red}(c)\), and for each component \(\mu\),
\begin{equation}\label{eq:reduced-energy-momentum-covariance}
 \mathcal S^{\rm Lor}_{A\to B}(I\otimes P_S^\mu)
 (\mathcal S^{\rm Lor}_{A\to B})^{-1}
 =\Lambda_{-\hat c}{}^\mu{}_{\nu}P_S^\nu .
\end{equation}
The right-hand side is the self-adjoint joint spectral operator with
symbol \(h_\mu(c,p)=(\Lambda_{-c}p)^\mu\) on its maximal domain
\[
 \left\{\chi\in L^2(\mathbb R,\dd c;\cH_S):
 \int_{\mathbb R}\dd c\int_{\mathbb R^2}|h_\mu(c,p)|^2\,
     \mu_{\chi(c)}(\dd p)<\infty\right\},
 \qquad \mu_v(\Delta)=\langle v,F_S(\Delta)v\rangle .
\]
\end{corollary}

\begin{proof}
Reflection preserves the rapidity cutoff. For \(|c|\le n\) both
\(\Lambda_{\pm c}[-n,n]^2\) lie in \([-ne^n,ne^n]^2\).
By spectral covariance the change of frame and its inverse therefore
carry localized sections into localized sections. On this core the
conjugated operator acts in the target fiber as
\(
 U_S(c)P_S^\mu U_S(-c)=(\Lambda_{-c}P_S)^\mu
\)
by \eqref{eq:ordinary-lorentz}. The cutoff projections defining
\(\cD_{\rm red}(z)\) increase strongly to the identity and commute
with the corresponding spectral multipliers. They consequently
approximate each vector in the respective graph norm, which gives
\eqref{eq:reduced-energy-momentum-covariance} on the full domains.
\end{proof}

For the scalar massive probe let \(z\) be the probe rapidity in either
chart. Then \((\mathcal S^{\rm Lor}_{A\to B}f)(c,z)=f(-c,z-c)\).
A packet near \((r_0,z_0)\) in the source is therefore near
\((-r_0,z_0-r_0)\) in the target. For a probe initially comoving with
\(B\), \(z_0=r_0\) and the target rapidity is localized near zero.
The source momentum observable, expressed in target coordinates by
\eqref{eq:reduced-energy-momentum-covariance}, has symbol \(p^\mu(z-c)\).
To read the target momentum on a source state, the inverse
conjugation gives the symbol \(p^\mu(z-r)\), whose spatial component
vanishes at \(z=r\).

\subsection{The covariant action on spacetime tests}

Return to the spin representation \(\Sigma_{\rm sp}\), its action
\(W_m\) and the Dirac operator \(D_m\) in \cref{sec:lorentz-qrf-dirac}.
For the two charts set
\[
 \mathcal E^{(A)}=C_c^\infty(\mathbb R_r\times\mathbb R^{1,1};\mathbb C^2),
 \qquad
 \mathcal E^{(B)}=C_c^\infty(\mathbb R_c\times\mathbb R^{1,1};\mathbb C^2).
\]
Let \(D^{(A)}\) and \(D^{(B)}\) act by \(D_m\) in the spacetime variable
of their respective charts. Applying \(W_m(c)\) after reflecting the
rapidity gives the test-space transformation
\begin{equation}\label{eq:dirac-off-shell-map}
 (\mathcal S^{\rm Dir,off}_{A\to B}\Psi)(c,x)
   =\Sigma_{\rm sp}(c)\Psi(-c,\Lambda_{-c}x).
\end{equation}

\begin{theorem}[Covariance on spacetime tests]\label{thm:dirac-off-shell-qrf}
The operator \(\mathcal S^{\rm Dir,off}_{A\to B}\) maps \(\mathcal E^{(A)}\)
linearly and bijectively onto \(\mathcal E^{(B)}\), and
\begin{equation}\label{eq:dirac-off-shell-intertwining}
 D^{(B)}\mathcal S^{\rm Dir,off}_{A\to B}
   =\mathcal S^{\rm Dir,off}_{A\to B}D^{(A)} .
\end{equation}
\end{theorem}

\begin{proof}
The pullback by the diffeomorphism \((c,x)\mapsto(-c,\Lambda_{-c}x)\)
preserves smoothness and compact support. The spin matrix is smooth
and invertible, and exchanging the chart variables gives the inverse.
In each fiber \eqref{eq:ordinary-dirac-intertwining} gives
\(D_mW_m(c)=W_m(c)D_m\). Applying it to \(\Psi(-c,\cdot)\) proves
the identity. Equivalently, conjugating \(D^{(A)}\) by the test-space
map gives \(D^{(B)}\) on \(\mathcal E^{(B)}\).
\end{proof}

A compactly supported spacetime solution of the homogeneous Dirac
equation has zero Cauchy data at a sufficiently early time and vanishes
by uniqueness. To pass from spacetime tests to physical wave functions,
we restrict their Fourier transforms to the positive mass shell.

\subsection{Positive-energy Dirac packets and changes of frame}

Fix \(m>0\). On \(\mathcal K_m=L^2(\mathbb R;\mathbb C^2)\) the free
Cauchy Hamiltonian is
\begin{equation}\label{eq:free-dirac-hamiltonian}
 H_m=-\ii\alpha^1\partial_x+\alpha^0m,\qquad
 \Dom(H_m)=H^1(\mathbb R;\mathbb C^2).
\end{equation}
In the unitary spatial Fourier convention with kernel
\((2\pi)^{-1/2}e^{-\ii kx}\), its symbol \(H(k)=\alpha^1 k+m\alpha^0\)
is Hermitian and satisfies \(H(k)^2=(k^2+m^2)I\).
Thus \(\|H(k)v\|^2=(k^2+m^2)\|v\|^2\). The maximal Hermitian
multiplier is self-adjoint and its domain consists exactly of the data
with \(k\widehat\psi(k)\in L^2\), giving the stated Sobolev domain.
Write
\begin{equation}\label{eq:positive-energy-subspace}
 \mathcal K_{m,+}=E_{H_m}((0,\infty))\mathcal K_m
\end{equation}
for the positive spectral subspace of the free Dirac operator, as in Thaller~\cite{Thaller1992}.

Write \(p(\theta)=m(\cosh\theta,\sinh\theta)=(E,k)\). In the gamma basis
of \cref{sec:lorentz-qrf-dirac} the rest spinor \(e=(1,1)^{\mathsf T}/\sqrt2\)
gives the positive-energy spinor
\[
 u(\theta)=\sqrt m\,\Sigma_{\rm sp}(\theta)e
    =\sqrt{m/2}\,(e^{\theta/2},e^{-\theta/2})^{\mathsf T}.
\]
For \(F\in C_c^\infty(\mathbb R)\) the reconstructed packet is
\begin{equation}\label{eq:dirac-packets}
 (\mathcal J_m F)(x)=\frac1{\sqrt{2\pi}}\int_{\mathbb R}
    u(\theta)F(\theta)e^{-\ii p(\theta)\cdot x}\,\dd\theta,
 \qquad p\cdot x=p^0x^0-p^1x^1 .
\end{equation}
Denote the space of these smooth packets by \(\mathrm{Sol}_{m,+}^\infty\). The same
formula \eqref{eq:covariant-spinor-action} defines \(W_m(a)\) on all
smooth spacetime spinors, in particular on these packets.
Their Cauchy data are Schwartz. On a spacelike affine Cauchy line
\(\mathcal C\), with future unit conormal \(n_\mu\) and induced length
measure \(\dd\ell\), the Dirac current pairs two packets by
\begin{equation}\label{eq:dirac-current-inner-product}
 \langle\psi,\phi\rangle_{\mathcal C}
    =\int_{\mathcal C}\bar\psi\gamma^\mu n_\mu\phi\,\dd\ell,
 \qquad \bar\psi=\psi^\dagger\gamma^0 .
\end{equation}
For a spacetime test spinor \(\xi\) use the Fourier convention and shell
map
\[
 \widehat\xi(p)=\int_{\mathbb R^{1,1}}e^{\ii p\cdot x}\xi(x)\,\dd^2x,
 \qquad
 (A_m\xi)(\theta)=m^{-1/2}\bar u(\theta)\widehat\xi(p(\theta)).
\]

\begin{proposition}[Cauchy data, flux and mass-shell restriction]\label{prop:dirac-packets}
The Cauchy-data map of \(\mathcal J_m\) extends to a unitary from
\(L^2(\mathbb R,\dd\theta)\) onto \(\mathcal K_{m,+}\).
On every spacelike affine Cauchy line \eqref{eq:dirac-current-inner-product}
gives the same inner product on packets. Denote their Hilbert completion
in this norm by \(\cH_{m,+}^{\rm Dir}\).
For \((T(a)F)(\theta)=F(\theta-a)\) one has
\[
 W_m(a)\mathcal J_m F=\mathcal J_m T(a)F\qquad(F\in C_c^\infty(\mathbb R)).
\]
Moreover, \(A_m:C_c^\infty(\mathbb R^{1,1};\mathbb C^2)
\to L^2(\mathbb R,\dd\theta)\) has dense range and satisfies
\(A_mD_m\xi=0\) and \(A_mW_m(a)\xi=T(a)A_m\xi\).
\end{proposition}

\begin{proof}
Since \(\gamma^0e=e\), gamma covariance gives
\((\gamma^\mu p_\mu(\theta)-m)u(\theta)=0\).
Thus the packets solve the Dirac equation. Direct multiplication gives
\(u^\dagger u=E\) and \(\bar u u=m\). At time zero the spatial Fourier
transform of \(\mathcal J_mF\) is \(u(\theta)F(\theta)/E\). With
the Jacobian \(\dd k=E\,\dd\theta\), Plancherel gives its squared norm
\(\int|F|^2\dd\theta\). At \(k=m\sinh\theta\), the
spectral projections of the symbol are
\[
 \Pi_+(k)=\frac{I+H(k)/E}{2}=\frac{u(\theta)u(\theta)^\dagger}{E},
 \qquad \Pi_-(k)=I-\Pi_+(k).
\]
For a Borel energy set \(D\) the spectral projection in Fourier
coordinates is \(\mathbf1_D(E)\Pi_+(k)+\mathbf1_D(-E)\Pi_-(k)\).
Given \(\psi\in\mathcal K_{m,+}\), set
\(F(\theta)=u(\theta)^\dagger\widehat\psi(m\sinh\theta)\).
Then \(uF/E=\widehat\psi\) almost everywhere and
\(\|F\|_{L^2(\dd\theta)}=\|\psi\|_{L^2(\dd x)}\). This gives the
inverse. Under \(W_m(a)\) the spinor and energy-momentum vector in the packet
integrand become \(u(\theta+a)\) and \(p(\theta+a)\).
Changing the integration variable proves the intertwining identity for smooth packets.
Since \(T(a)\) is strongly continuous and unitary on \(L^2(\dd\theta)\), this action extends to a strongly continuous unitary group on the packet completion.

For the flux, parametrize the line by
\(x(y)=x_0+y(\sinh\eta,\cosh\eta)\), with
\(n_\mu=(\cosh\eta,-\sinh\eta)\) and \(\dd\ell=\dd y\).
Put \(F_{\eta,x_0}(\lambda)=e^{-\ii p(\lambda+\eta)\cdot x_0}F(\lambda+\eta)\).
Substitution of \(\theta=\lambda+\eta\) into \eqref{eq:dirac-packets} gives
\[
 \Sigma_{\rm sp}(-\eta)(\mathcal J_m F)(x(y))
          =(\mathcal J_m F_{\eta,x_0})(0,y).
\]
By \eqref{eq:gamma-covariance} and
\(\Sigma_{\rm sp}^\dagger\gamma^0\Sigma_{\rm sp}=\gamma^0\), contracting
the current with \(n_\mu\) gives the ordinary product of these transformed
spinors. Spatial Plancherel now gives the flux
\(\int\overline{F_{\eta,x_0}}G_{\eta,x_0}\dd\lambda
 =\int\overline F G\dd\theta\). This equality of continuous forms
extends to the packet completion.

It remains to identify the restriction of spacetime tests. The Euclidean
norm of \(p(\theta)\) grows as \(e^{|\theta|}\), while
\(\|u(\theta)\|=O(e^{|\theta|/2})\). For a Schwartz spinor \(G\) set
\(s(G)=\sup_p(1+|p|)\|G(p)\|\). Then
\[
 |A_m\xi(\theta)|\le C_m s(\widehat\xi)e^{-|\theta|/2}.
\]
Its square is integrable. This estimate proves continuity from the
Schwartz topology to the rapidity Hilbert space, and higher weights yield
faster decay. Integration by parts gives
\(\widehat{D_m\xi}(p)=(\gamma^\mu p_\mu-m)\widehat\xi(p)\), and
the adjoint spinor satisfies \(\bar u(\gamma^\mu p_\mu-m)=0\).
Thus \(A_mD_m\xi=0\). The boost law follows from
\[
 \widehat{W_m(a)\xi}(p)=\Sigma_{\rm sp}(a)\widehat\xi(\Lambda_{-a}p),
 \qquad
 \bar u(\theta)\Sigma_{\rm sp}(a)=\bar u(\theta-a).
\]

For density fix \(F\in C_c^\infty(\mathbb R)\) and let
\(\theta(k)=\operatorname{arsinh}(k/m)\). Pick
\(\rho\in C_c^\infty(\mathbb R)\) with \(\rho(0)=1\).
Prescribe a Schwartz spinor \(\xi\) by its Fourier transform,
\[
 \widehat\xi(p^0,k)=\rho(p^0-\sqrt{k^2+m^2})\,
            m^{-1/2}u(\theta(k))F(\theta(k)).
\]
The right-hand side is smooth with compact support. On the shell,
\(\bar u u=m\) gives \(A_m\xi=F\). Cutting off \(\xi\) smoothly in
spacetime gives compactly supported tests converging to \(\xi\) in the
Schwartz topology. Their restrictions converge to \(F\) in rapidity
norm, and such \(F\) are dense.
\end{proof}

Henceforth \(\mathcal J_m\) also denotes the resulting unitary
\(L^2(\dd\theta)\to\cH_{m,+}^{\rm Dir}\). For general \(F\in L^2(\dd\theta)\),
the completed packet defines a weak
solution through its tempered Dirac pairing
\[
 \mathcal L_F(\xi)=\sqrt{m/(2\pi)}\,
                  \langle F,A_m\xi\rangle_{L^2(\dd\theta)}.
\]
For compact packet amplitudes, Fubini gives
\(\mathcal L_F(\xi)=\int\overline{\mathcal J_m F}(x)\xi(x)\,\dd^2x\)
with the Dirac adjoint in the integrand. The restriction estimate extends
this pairing continuously in \(F\) and \(\xi\), and
\(A_mD_m\xi=0\) gives the weak equation
\(\mathcal L_F(D_m\xi)=0\). Density of the range of \(A_m\) makes the
correspondence \(F\mapsto\mathcal L_F\) injective.

We can now use \(\cH_S=\cH_{m,+}^{\rm Dir}\) and \(U_S(a)=W_m(a)\)
in \cref{thm:two-frame-reduction}. The reduced Hilbert spaces are
\[
 \cH_{\rm Dir}^{(A)}=L^2(\mathbb R,\dd r;\cH_{m,+}^{\rm Dir}),\qquad
 \cH_{\rm Dir}^{(B)}=L^2(\mathbb R,\dd c;\cH_{m,+}^{\rm Dir}).
\]

\begin{theorem}[Change of frame for positive-energy Dirac solutions]\label{thm:dirac-on-shell-qrf}
The fixed reductions induce a unitary
\(\mathcal S^{\rm Dir,on}_{A\to B}:\cH_{\rm Dir}^{(A)}
\to\cH_{\rm Dir}^{(B)}\).
On the dense subspace
\(C_c^\infty(\mathbb R_r)\odot\mathrm{Sol}_{m,+}^\infty\)
its pointwise representative is
\begin{equation}\label{eq:dirac-on-shell-map}
 (\mathcal S^{\rm Dir,on}_{A\to B}\Psi)(c,x)
        =\Sigma_{\rm sp}(c)\Psi(-c,\Lambda_{-c}x)
\end{equation}
\end{theorem}

\begin{proof}
In the relative-rapidity fiber, \cref{thm:explicit-lorentz-qrf} gives
\(W_m(c)\Psi(-c)\). For smooth packets this is
\eqref{eq:dirac-on-shell-map}. For general states use the unitary
reconstruction of \cref{prop:dirac-packets} in each fiber. Since
\(W_m(c)\mathcal J_m=\mathcal J_mT(c)\), the action on the joint
amplitude \(F\in L^2(\mathbb R_r\times\mathbb R_\theta)\) is
\[
 F(r,\theta)\longmapsto
     \bigl[(c,\theta)\longmapsto F(-c,\theta-c)\bigr]
 \quad\text{almost everywhere}.
\]
The substitution preserves Lebesgue measure and is inverted by the
same formula with the chart labels exchanged. It therefore takes the
whole positive-energy space unitarily onto its counterpart in the
other frame. The two components of the spinor \(u(\theta)F(\theta)\)
encode one scalar amplitude per momentum, in agreement with the trivial
massive little group of the connected \(1+1\)-dimensional Poincar\'e group.
\end{proof}

\begin{corollary}[Compatibility of the two Dirac actions]\label{cor:dirac-shell-compatibility}
For \(X=A,B\), let \(B^{(X)}\) apply \(\mathcal J_m A_m\) in each
relative-rapidity fiber of a joint test in \(\mathcal E^{(X)}\).
Then \(B^{(X)}\) has dense range in \(\cH_{\rm Dir}^{(X)}\), and
\[
 B^{(B)}\mathcal S^{\rm Dir,off}_{A\to B}
    =\mathcal S^{\rm Dir,on}_{A\to B}\,B^{(A)}
       \quad\text{on }\mathcal E^{(A)} .
\]
\end{corollary}

\begin{figure}[htbp]
\centering
\begin{tikzcd}[row sep=3.8em, column sep=9em]
  \mathcal E^{(A)}
    \arrow[r, "{\mathcal S^{\rm Dir,off}_{A\to B}}", "\text{test-space isomorphism}"']
    \arrow[d, "{B^{(A)}}"', "\text{dense range}"] &
  \mathcal E^{(B)}
    \arrow[d, "{B^{(B)}}", "\text{dense range}"'] \\
  \cH_{\rm Dir}^{(A)}
    \arrow[r, "{\mathcal S^{\rm Dir,on}_{A\to B}}", "\text{unitary}"'] &
  \cH_{\rm Dir}^{(B)}
\end{tikzcd}
\caption{For \(m>0\), the mass-shell maps \(B^{(X)}=\mathcal J_m A_m\), applied fiberwise,
intertwine the two actions on every jointly smooth, compactly supported test. In each chart \(B^{(X)}\) induces a unitary from the completion
of \(\mathcal E^{(X)}/\Ker B^{(X)}\) in the norm
\(\|[\Psi]\|=\|B^{(X)}\Psi\|_{\cH_{\rm Dir}^{(X)}}\) onto \(\cH_{\rm Dir}^{(X)}\).}
\label{fig:dirac-shell-square}
\end{figure}
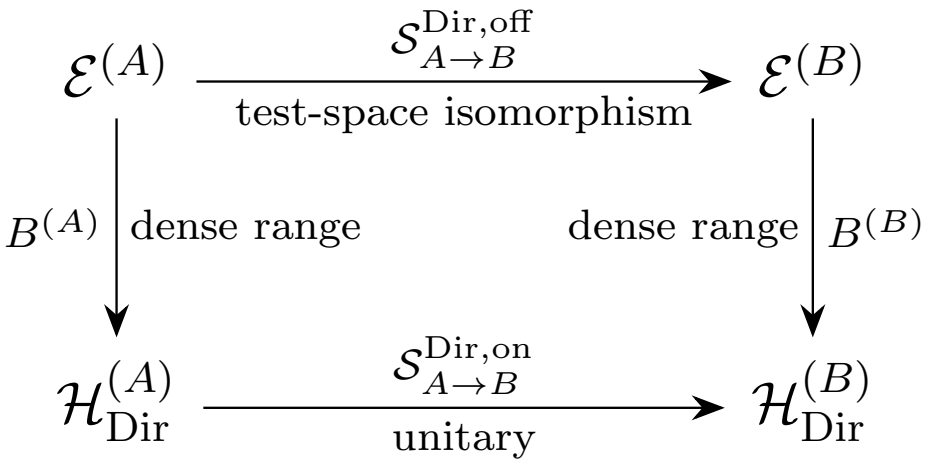

\begin{proof}
For \(\Psi\in\mathcal E^{(A)}\), all spacetime slices
\(\Psi(r,\cdot)\) have support in a fixed compact set. Every weighted
spacetime derivative varies uniformly in \(r\) on this set, so
\(r\mapsto\Psi(r,\cdot)\) is a continuous, compactly supported map into
Schwartz space. Fourier transformation and the restriction estimate in
\cref{prop:dirac-packets} show that \(r\mapsto A_m\Psi(r,\cdot)\) is
continuous, compactly supported and valued in \(L^2(\dd\theta)\).
Thus \(B^{(A)}\) is defined on every joint test. The same argument applies in chart \(B\). Higher Schwartz weights absorb the growth of \(u\) in
the reconstruction integral. The range contains elementary tensors of
smooth compact frame amplitudes with \(\mathcal J_m A_m\xi\) in the
probe factor. Their span is dense by \cref{prop:dirac-packets} and the
density of scalar frame tests. In each fiber the two paths around
\cref{fig:dirac-shell-square} agree by
\(A_mW_m(c)=T(c)A_m\) and \(\mathcal J_mT(c)=W_m(c)\mathcal J_m\).
\end{proof}

The construction gives a one-particle spacetime description relative to
the orientation of an ideal frame. Its geometric data are the opposite
rapidity coordinates \(r,c\) and the boosted spacetime argument in
\eqref{eq:dirac-on-shell-map} in fixed Minkowski geometry.
Favalli and Smerzi~\cite[Eqs.~(116)--(120)]{FavalliSmerzi2022}
condition a probe on clock and rod coordinates and neglect the reference
kinetic energy to obtain an approximate Dirac equation. Here the free
Dirac operator is given, and the frame transformation acts exactly on its
positive-energy solutions.

\section{Discussion}\label{sec:scope}

In the canonical description the mixed kinetic term records which particle supplies the origin. The source momentum \(p_B\) contributes to both target momenta, while the probe momentum is carried to the new probe momentum. For the prescribed separated target, the mixed term in the source cancels the frame matrix that would otherwise multiply the new probe momentum. Its coefficient can therefore be read off before either mass term is specified. This is a kinematical constraint on a first-order ansatz. Whether a proposed interaction also transforms covariantly depends on its own operator form and domain.

For ideal boost frames the relative rapidity and the probe state carry all the information left after reduction. One can change frame on a compactly supported spacetime test, where the spin matrix acts on two components, or on its reconstructed positive-energy state, where the boost translates a single rapidity amplitude. The two prescriptions agree on every smooth, compactly supported joint test. The images of these tests under mass-shell restriction and reconstruction are dense in the positive-energy space, where continuity determines the change of frame. In both the canonical and the Lorentz constructions a controlled transformation precedes the exchange of frame labels. That common order alone provides no intertwiner between their Hilbert spaces.

The group average removes a common boost. Translations enter through the probe energy and momentum. A reduction by spacetime translations as well would require degrees of freedom for the frame origins. The regular rapidity representation also makes each reduction onto the full reduced space. For frames with imperfectly distinguishable orientations, the images may be proper subspaces. One would then have to identify those images and establish the physical inner product on them before composing the reductions.

The use of an additive rapidity is specific to collinear boosts. Higher-dimensional Lorentz groups would require a different representation-theoretic analysis, of the kind developed by Takahashi~\cite{Takahashi1963}.

\appendix

\section{Reduction with one ideal orientation frame}\label{app:unimodular}

\subsection{The regular frame on a unimodular group}

Let \(G\) be a locally compact second-countable Hausdorff unimodular group
with identity \(e\) and Haar measure \(\dd g\). An ideal orientation frame
carries the left regular representation on \(L^2(G,\dd g)\). Let the probe
carry a strongly continuous unitary representation \(U_S\) on \(\cH_S\).
The diagonal representation on the space of square-integrable sections
\(\cH_{\rm kin}=L^2(G,\dd g;\cH_S)\) acts by
\[
 (U_{\rm glob}(h)\psi)(g)=U_S(h)\psi(h^{-1}g).
\]
Fix a dense linear subspace \(\cD_S\subset\cH_S\) invariant under
\(U_S(G)\). Take \(\Phi_G=\mathcal T(G)\odot\cD_S\), with
\(\mathcal T(G)=C_c(G)\), or \(C_c^\infty(G)\) when \(G\) is a Lie group.
These test sections form a dense invariant subspace of \(\cH_{\rm kin}\).
Define the reduction and averaged form on tests by
\begin{align}
 R_G\psi&=\int_G U_S(g^{-1})\psi(g)\dd g,\qquad
 (\psi,\varphi)_G
 =\int_G \langle\psi,U_{\rm glob}(h)\varphi\rangle_{\rm kin}\dd h .
 \label{eq:one-frame-average}
\end{align}
The vector integrand is continuous with compact support, so its Bochner
integral exists. The scalar integrand vanishes outside the compact set
\((\supp\psi)(\supp\varphi)^{-1}\).

\begin{theorem}[Averaging a unimodular ideal frame]\label{thm:unimodular-pn-reduction}
For \(\psi,\varphi\in\Phi_G\),
\[
 (\psi,\varphi)_G=\langle R_G\psi,R_G\varphi\rangle_{\cH_S}.
\]
The form is positive semidefinite with null space \(\ker R_G\).
The induced isometry extends to a unitary
\(\overline R_G:\overline{\Phi_G/\ker R_G}\to\cH_S\), where completion
uses the norm induced by the averaged form. If \(V_n\) is a decreasing
relatively compact neighborhood basis at \(e\), \(\chi_n\in\mathcal T(G)\)
are nonnegative with support in \(V_n\) and integral one, and
\(s_n\in\cD_S\) tends to \(s\in\cH_S\), then
\[
  (\overline R_G)^{-1}s=\lim_{n\to\infty}[\chi_n s_n].
\]
\end{theorem}

\begin{proof}
For fixed \(h\) put \(g=hk\), using left invariance. Then, for fixed
\(k\), put \(r=hk\), using right invariance. Unimodularity enters at
this second substitution (for Lie groups see \cite[Sec.~34.4]{EtingofLie}).
Tonelli's theorem gives the integrable majorant
\[
 \int_G\dd h\int_G\dd g\,\|\psi(g)\|\,\|\varphi(h^{-1}g)\|
 =\|\psi\|_{L^1(G;\cH_S)}\|\varphi\|_{L^1(G;\cH_S)} .
\]
Fubini's theorem now applies to the inner products. Since \(h=rk^{-1}\),
\begin{align*}
 (\psi,\varphi)_G
 &=\int_G\dd r\int_G\dd k\,
     \langle\psi(r),U_S(rk^{-1})\varphi(k)\rangle \\
 &=\int_G\dd r\int_G\dd k\,
     \langle U_S(r^{-1})\psi(r),U_S(k^{-1})\varphi(k)\rangle
   =\langle R_G\psi,R_G\varphi\rangle .
\end{align*}
This gives the null space and the quotient isometry. For surjectivity,
choose a decreasing neighborhood basis \(V_n\) at \(e\) with relatively
compact members. Local compactness gives nonnegative \(\chi_n\in C_c(G)\)
supported in \(V_n\) with Haar integral one. Smooth bump functions give
the same choice for \(C_c^\infty(G)\). Given \(s\in\cH_S\), take any
\(s_n\in\cD_S\) tending to \(s\). Positivity and normalization give
\[
 \|R_G(\chi_n s_n)-s\|
 \leq \|s_n-s\|
     + \sup_{g\in V_n}\|U_S(g^{-1})s-s\|\longrightarrow 0 .
\]
Strong continuity at \(e\) gives convergence of the second term.
Thus the quotient classes are Cauchy, and the extension of the isometry
takes their limit to \(s\). This proves surjectivity and independence
of the approximating sequences.
\end{proof}

The frame orientation has spectral measure \(E_B(\Delta)=M_{\mathbf1_\Delta}\).
The unitary trivializing the diagonal action is
\[
 J=\int_G E_B(\dd g)\otimes U_S(g^{-1}),\qquad
 (J\psi)(g)=U_S(g^{-1})\psi(g).
\]
This is the regular-representation absorption equivalence
\cite[Lemma~4.2, Corollary~1]{Fell1962} in frame coordinates.
Its inverse multiplies by \(U_S(g)\). In particular,
\((JU_{\rm glob}(h)J^{-1}F)(g)=F(h^{-1}g)\), and on tests
\(R_G\psi=\int_G(J\psi)(g)\dd g\). The integral applies on
\(L^1(G;\cH_S)\), which contains \(J\Phi_G\).

For each \(s\in\cH_S\), the section \(F_s(g)=U_S(g)s\) is continuous and
satisfies \(F_s(hg)=U_S(h)F_s(g)\). Conversely, this equivariance fixes
a section everywhere once its value at \(e\) is given. For \(s=R_G\psi\)
the equality
\[
 \int_G\langle F_s(g),\varphi(g)\rangle\dd g
   =\langle s,R_G\varphi\rangle=(\psi,\varphi)_G
\]
identifies \(F_s\) with the representative of the averaged functional on
tests. Thus evaluating the physical vector at the identity means taking
\(F_s(e)=s\) on this distinguished representative. The section is locally
square integrable. If \(G\) is noncompact and \(s\ne0\), its constant norm
gives infinite kinematical norm. The regular frame assumption fixes the
space of orientations to be \(G\) itself. A frame whose orientation has
a stabilizer \(H\) has an orbit \(G/H\). Extending the reduction to such a
frame requires control of the stabilizer action on the probe and of the
associated physical system space \cite[Lemma~8 and Corollary~2]{Hamette2021}.

\subsection{Boost rapidities and reconstruction of a physical class}\label{app:boost-sector}

Choose the connected boost group \(SO^+(1,1)\simeq(\mathbb R,+)\),
with Lebesgue measure in rapidity \(a\). The ideal frame has orientation
operator \((\hat a_B f)(a)=a f(a)\). Its spectral projections multiply by
\(\mathbf1_\Delta(a)\). Let \(\Phi_B=C_c^\infty(\mathbb R)\odot\cD_S\),
where \(\cD_S\) is the dense invariant space of smooth vectors of \(U_S\).
For this one frame write
\[
 (U_{\rm glob}(\omega)\psi)(a)=U_S(\omega)\psi(a-\omega),\qquad
 R_B^{(1)}\psi=\int_{\mathbb R}U_S(-a)\psi(a)\dd a .
\]
The coordinate \(a\) is the frame rapidity. In the two-frame reduction
there is also a relative rapidity \(r=b-a\). Applying the displayed
integral to \(a\mapsto\psi(a,a+r)\) at fixed \(r\) yields
\((R_A\psi)(r)\).

\begin{theorem}[Ideal boost reduction and inverse]\label{thm:boost-sector-reduction}
For \(\psi,\varphi\in\Phi_B\) the boost-averaged form satisfies
\[
 \int_{\mathbb R}\langle\psi,U_{\rm glob}(\omega)\varphi\rangle_{\rm kin}
        \dd\omega
   =\langle R_B^{(1)}\psi,R_B^{(1)}\varphi\rangle_{\cH_S}.
\]
This positive semidefinite form has null space \(\ker R_B^{(1)}\), and
\(\overline R_B^{(1)}\) is a unitary from the completed quotient onto \(\cH_S\).
Let \(\chi_n\in C_c^\infty(\mathbb R)\) be any nonnegative functions of
integral one supported in \([-1/n,1/n]\). For any \(s\in\cH_S\) and any sequence
\(s_n\in\cD_S\) converging to \(s\),
\[
 (\overline R_B^{(1)})^{-1}s=\lim_{n\to\infty}[\chi_n s_n]
\]
in the physical norm.
\end{theorem}

\begin{proof}
In \cref{thm:unimodular-pn-reduction} put \(g^{-1}=-a\) and
\(V_n=[-1/n,1/n]\). The estimate in its proof bounds the reconstruction
error by \(\|s_n-s\|+\sup_{|a|\leq1/n}\|U_S(-a)s-s\|\).
To identify the rapidity representative explicitly, set \(a=b-\omega\)
in the pointwise boost average of a test section. This gives
\[
 \int_{\mathbb R}U_S(\omega)\psi(b-\omega)\dd\omega
   =U_S(b)\int_{\mathbb R}U_S(-a)\psi(a)\dd a
   =U_S(b)R_B^{(1)}\psi .
\]
Evaluating at \(b=0\) recovers the reduced probe vector.
\end{proof}

In trivialized coordinates the invariant section with reduced vector
\(s\) is constant. The notation \(|\mathbf1_B\rangle\otimes s\) denotes its
functional on compactly supported test sections, obtained by pairing
with \(s\) and integrating over rapidity. This is the distributional
interpretation of the ket \cite{deLaMadrid2005}. The map between two
perspectives in \cref{thm:explicit-lorentz-qrf} uses one reduction for
each choice of frame.

\section{Combined result}\label{sec:main-theorem}

\begin{theorem}\label{thm:final}
For the fixed-time change of frame in \cref{sec:kinematics}, conjugation acts on the canonical variables by \eqref{eq:pos-action} and \eqref{eq:mom-action}. In particular, \(\hat\pi_S\) pulls back to \(\hat p_S\), and \(\hat p_S-\hat p_B\) transforms as in \eqref{eq:canonical-difference}. The class \eqref{eq:first-order-source-class} is invariant up to spinor relabeling, with normal form \eqref{eq:first-order-normal-form} and the mutually inverse coefficient relations \eqref{eq:coefficient-relations-forward} and \eqref{eq:coefficient-relations-inverse}. The image of a separated Dirac source is separated exactly when the kinetic coefficient of the exchanged frame particle vanishes, with full matching conditions \eqref{eq:separated-matching}. The prescribed target \eqref{eq:normal-form-target-dirac} has the unique preimage \eqref{eq:normal-form-corrected-source}, including transport of the self-adjoint domain.

For the unitary probe representation of \cref{sec:rapidity-boosts}, the controlled boost \eqref{eq:direct-integral-boost} is unitary. Its action on energy and momentum is \eqref{eq:operator-lorentz} on the maximal spectral domains, with a common invariant core, and it preserves the mass Casimir on its full domain. For two ideal rapidity frames with the fixed reductions of \cref{sec:lorentz-qrf}, the averaged form \eqref{eq:two-frame-physical-form} is positive semidefinite and both reductions are unitary from the same physical completion onto their respective reduced Hilbert spaces. Their unique change of perspective acts by \((\mathcal S^{\rm Lor}_{A\to B}\varphi)(c)=U_S(c)\varphi(-c)\) almost everywhere, and transports energy and momentum according to \eqref{eq:reduced-energy-momentum-covariance} when the translation generators are given as in \cref{sec:rapidity-boosts}.

For the free Dirac probe of mass \(m>0\), the off-shell map \eqref{eq:dirac-off-shell-map} intertwines the Dirac operators on the joint test spaces. The change induced by the two reductions on positive-energy solutions is the unitary of \cref{thm:dirac-on-shell-qrf}. The fiberwise mass-shell map followed by reconstruction intertwines these two changes of perspective.
\end{theorem}

\begin{proof}
The canonical claims follow from \cref{lem:exact-action,cor:false-rule,thm:first-order-normal-form,cor:coefficient-relations,cor:nogo-separated,cor:corrected-generator-normal-form}.
For the boosts use \cref{prop:unitary-controlled-boost,thm:operator-lorentz,cor:mass-casimir}, then \cref{thm:two-frame-reduction,thm:explicit-lorentz-qrf,cor:reduced-energy-momentum-covariance} for the reduced spaces. The Dirac statements are \cref{thm:dirac-off-shell-qrf,thm:dirac-on-shell-qrf,cor:dirac-shell-compatibility}.
\end{proof}

\renewcommand{\bibliofont}{\fontsize{9}{10}\selectfont}

\end{document}